\documentclass[a4paper,11pt]{article}
\usepackage{jinstpub} 

\title{Timing-based suppression of solid-target background in gaseous kaonic atom spectroscopy with SIDDHARTA-2 Veto-1}

\author[1]{M A Iliescu,}
\author[1,*]{F Sgaramella,\note[*]{(Corresponding Author)}}
\author[1,17,8]{D Sirghi,}
\author[1,8]{F Sirghi,}
\author[3,1]{L Abbene,}
\author[1,4]{F Artibani,}
\author[1]{M Bazzi,}
\author[5,6]{G Borghi,}
\author[7,1]{D Bosnar,}
\author[8]{M Bragadireanu,}
\author[3,1]{A Buttacavoli,}
\author[5,6]{M Carminati,}
\author[1]{A Clozza,}
\author[1,2]{F Clozza,}
\author[9,1]{R Del Grande,}
\author[1]{L De Paolis,}
\author[1,10,11]{K Dulski,}
\author[5,6]{C Fiorini,}
\author[7]{I Fri\v{s}\v{c}i\'c,}
\author[1,\dagger]{C Guaraldo,}
\author[12]{M Iwasaki,}
\author[10,11,1]{A Khreptak,}
\author[1]{S Manti,}
\author[18]{J Marton,}
\author[10,11]{P Moskal,}
\author[14,15,1]{F Napolitano,}
\author[16]{H Ohnishi,}
\author[17,1]{K Piscicchia,}
\author[3,1]{F Principato,}
\author[1]{A Scordo,}
\author[10]{M Silarski,}
\author[10,11,1]{M Skurzok,}
\author[1]{A Spallone,}
\author[16,1]{K Toho,}
\author[1]{O Vazquez Doce,}
\author[13,1,\dagger]{J Zmeskal}
\author[1]{and C Curceanu}

\affiliation[1]{Laboratori Nazionali di Frascati INFN, Frascati, Italy}
\affiliation[2]{Università degli studi di Roma Tor Vergata, Dipartimento di Fisica, Roma, Italy}
\affiliation[3]{Department of Physics and Chemistry (DiFC)—Emilio Segrè, University of Palermo, Palermo, Italy}
\affiliation[4]{Università degli studi di Roma Tre, Dipartimento di Fisica, Roma, Italy}
\affiliation[5]{Politecnico di Milano, Dipartimento di Elettronica, Informazione e Bioingegneria, Milano, Italy}
\affiliation[6]{INFN Sezione di Milano, Milano, Italy}
\affiliation[7]{Department of Physics, Faculty of Science, University of Zagreb, Zagreb, Croatia}
\affiliation[8]{Horia Hulubei National Institute of Physics and Nuclear Engineering (IFIN-HH) Măgurele, Romania}
\affiliation[9]{Faculty of Nuclear Sciences and Physical Engineering, Czech Technical University in Prague, Břehová 7, 115 19, Prague, Czech Republic}
\affiliation[10]{Faculty of Physics, Astronomy, and Applied Computer Science, Jagiellonian University, Krakow, Poland}
\affiliation[11]{Center for Theranostics, Jagiellonian University, Krakow, Poland}
\affiliation[12]{RIKEN, Tokyo, Japan}
\affiliation[13]{Stefan-Meyer-Institut f\"ur Subatomare Physik, Vienna, Austria}
\affiliation[14]{Via A. Pascoli 06123, Perugia (PG), Italy, Dipartimento di Fisica e Geologia, Università degli studi di Perugia}
\affiliation[15]{INFN Sezione di Perugia, Via A. Pascoli – 06123 Perugia – Italia}
\affiliation[16]{Research Center for Accelerator and Radioisotope Science (RARiS), Tohoku University, Sendai, Japan}
\affiliation[17]{Centro Ricerche Enrico Fermi – Museo Storico della Fisica e Centro Studi e Ricerche “Enrico Fermi”, Roma, Italy}
\affiliation[18]{Technical University Vienna, Atominstitut, Stadionallee 2, 1020 Vienna}
\affiliation[\dagger]{deceased}

\emailAdd{Francesco.Sgaramella@lnf.infn.it}

\abstract{High-precision X-ray spectroscopy of kaonic atoms with gaseous targets is challenged by kaons stopping in the solid materials surrounding the gas volume. The resulting kaonic atom X-rays are synchronous with the signal and cannot be efficiently rejected by conventional timing selections. To address this limitation, the SIDDHARTA-2 collaboration developed a dedicated time-tagging detector (Veto-1) consisting of an outer barrel of plastic scintillators surrounding the experimental chamber. Its operating principle exploits the different moderation times of kaons in gaseous and solid materials: kaons stopping in the Kapton target walls undergo prompt nuclear absorption, whereas those stopping in the gas are absorbed only after a longer slowing-down process. By detecting the charged secondary particles emitted following nuclear absorption, the Veto-1 identifies and suppresses X-rays originating from solid materials while preserving those emitted by kaonic atoms formed in the gas. The detector performance was optimized through Monte Carlo simulations and validated using kaonic helium-4 data collected at a gas density of 2.25 g/l. An optimal time threshold of 5.6 ns was determined by maximizing the $S/\sqrt{B}$ figure of merit for the kaonic helium L$_\alpha$ transition. Experimentally, the Veto-1 selection reduced the dominant kaonic carbon $5g \rightarrow 4f$ transition from Kapton by $48 \pm 7 \,\%$, while decreasing the gaseous kaonic helium L$_\alpha$ signal by only $8 \pm 1 \,\%$, in agreement with the Monte Carlo predictions. These results demonstrate Veto-1 as both an effective background-rejection detector and a diagnostic tool for identifying the origin of kaonic atom X-rays, providing a methodology for experiments employing gaseous targets.}


\begin{document}
\maketitle
\flushbottom

\section{Introduction}
\noindent
Kaonic atoms provide direct access to the low-energy antikaon-nucleon interaction in the strangeness sector and play a central role in the experimental study of the strong interaction \cite{Curceanu:2019uph, Curceanu:2026zjg}. In particular, the measurement of kaonic deuterium is required, together with kaonic hydrogen, to constrain the isospin-dependent scattering lengths of the $\bar{K}N$ system and to discriminate among the available theoretical descriptions \cite{Cieply:2016jby}. The first measurement of kaonic deuterium X-rays is the main goal of the SIDDHARTA-2 experiment at the DA$\Phi$NE $e^+e^-$ collider \cite{Milardi:2018sih,Milardi:2021khj,Milardi:2024efr}.\\
The use of gaseous targets is mandatory in precision measurements of light kaonic atoms. In hydrogen isotopes and helium, the Stark-mixing mechanism strongly suppresses the X-ray yield when the target density increases \cite{Jensen:2001ax,Jensen:2002wq}, therefore a low-density gas target is essential to keep it at a measurable level \cite{PhysRevLett.3.61}. This point is especially important for kaonic deuterium, whose yield is expected to be much smaller than the already challenging kaonic hydrogen one \cite{SIDDHARTA:2013ftj}.\\ 
Gaseous targets introduce, however, an experimental complication. 
In order to reach the optimal gas stopping density without employing high pressure and, consequently, thick walls that would block the emergent X-rays of interest, the gas has to be enclosed in a cryogenic thin-walled cell equipped with a 150 $\mu$m thick Kapton window, ensuring an X-ray transmission of 80\% at 7 keV. In the SIDDHARTA-2 apparatus \cite{Sirghi:2023wok}, the target cell is made out of Kapton (C$_{22}$H$_{10}$N$_{2}$O$_{5}$), mounted on an aluminium support structure. A sizeable fraction of $K^{-}$ stops in these solid elements, rather than in the gas volume, producing kaonic atoms and prompt X-rays that survive the background suppression based on the kaon trigger and SDD timing selections \cite{Sgaramella:2023orc}. For the low-yield kaonic deuterium measurement, this background must be rejected as efficiently as possible.\\
To address this issue, the SIDDHARTA-2 collaboration developed a dedicated scintillator-based detector (Veto-1) designed to distinguish delayed nuclear absorption secondaries from gas-moderated stopped kaons from the ones produced by the promptly stopped ones in solid materials, through timing information. Its performance was validated with a kaonic helium-4 commissioning run. Kaonic helium is an ideal benchmark because the L-series transitions are well known \cite{Sgaramella:2023jsc} and intense enough \cite{Sirghi:2023scw,Sgaramella:2024mnb} to allow a direct comparison between the helium signal from the gas and the carbon signal originating from the target cell's Kapton window. In this paper we describe the Veto-1 detector, summarize the Monte Carlo expectations, and present the background suppression factor measured with kaonic helium-4 data.

\section{The SIDDHARTA-2 Veto-1 system}
\begin{figure}[htbp]
    \centering
    \includegraphics[width=0.6\textwidth]{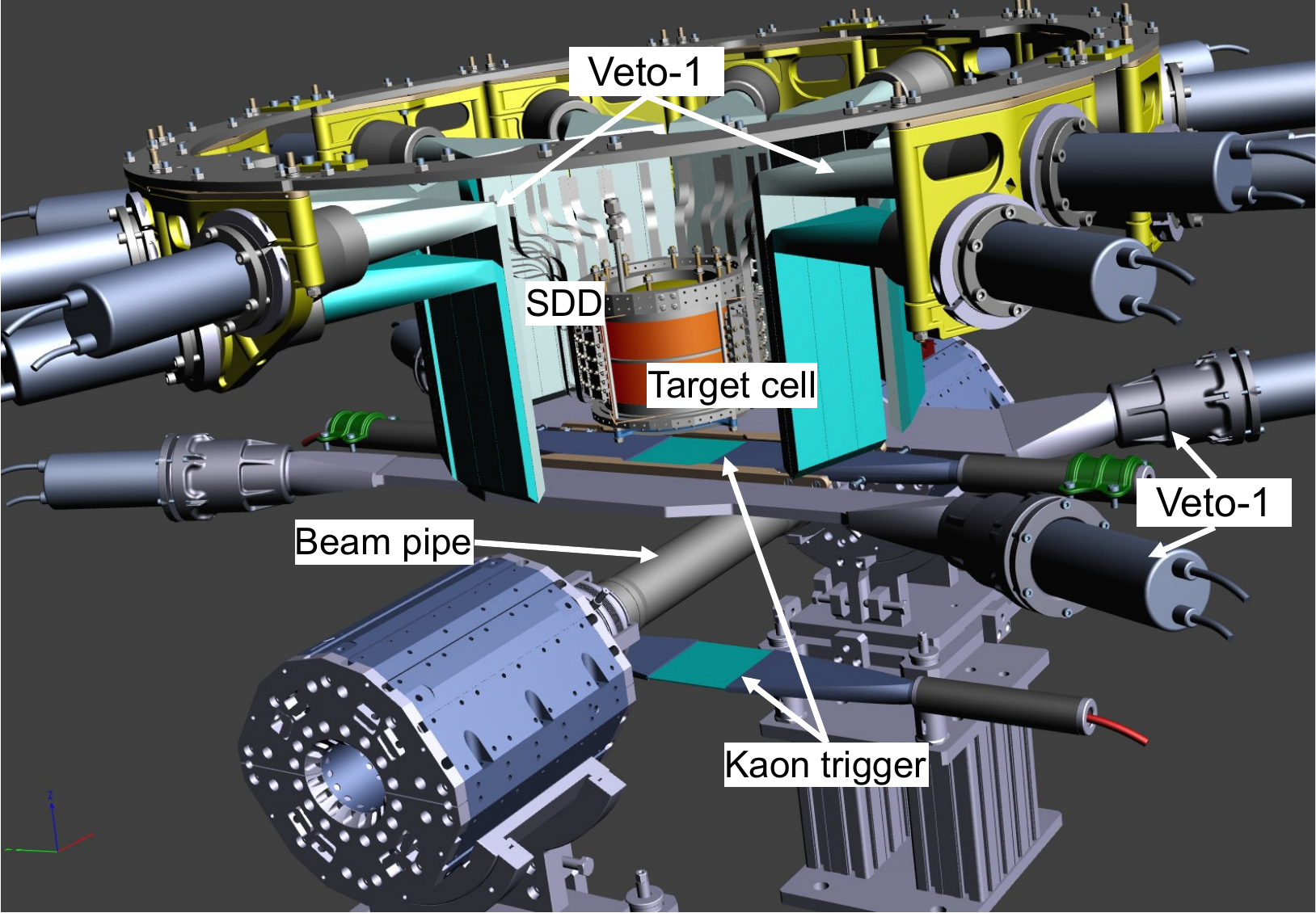}
    \includegraphics[width=0.35\textwidth]{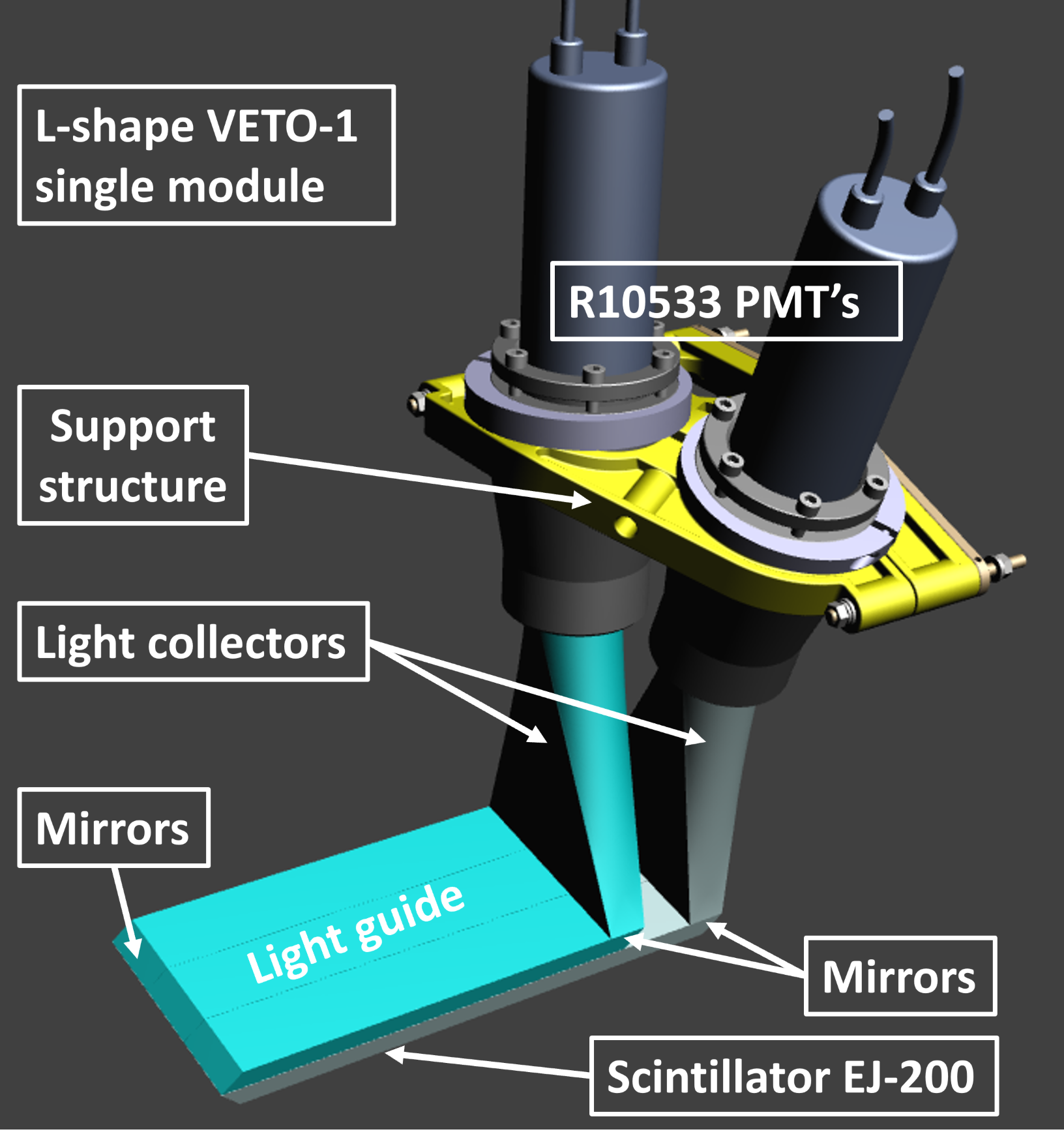}
    \caption{Left: schematic view of the Veto-1 system in the SIDDHARTA-2 apparatus surrounding the vacuum chamber hosting the cryogenic target and the SDD arrays. Right: schematic view of one Veto-1 module with scintillator, light guides, mirrors and photomultipliers.}
    \label{fig:v1_layout}
\end{figure}

\noindent
The SIDDHARTA-2 apparatus \cite{Sirghi:2023wok} was designed to perform high-precision X-ray spectroscopy of kaonic atoms at DA$\Phi$NE collider. Low-momentum kaon pairs produced in $\phi \rightarrow K^+K^-$ decays are identified by a plastic-scintillator kaon trigger and slowed down by a degrader before entering a cryogenic gaseous target surrounded by 384 Silicon Drift Detectors (SDDs) \cite{Miliucci:2021wbj, Miliucci:2022lvn}. \\
In addition to the electromagnetic background rejection based on trigger and SDD timing, the apparatus includes dedicated veto detectors for the suppression of hadronic background.
The Veto-1 system is the outermost veto detector of the setup and surrounds the vacuum chamber hosting the target cell and the SDDs, as shown in Fig. \ref{fig:v1_layout}. 
In the gaseous target, kaon slowing down and capture typically require about 7--9 ns, whereas kaons stopping in the Kapton windows or other solid components are absorbed on a significantly shorter timescale. In the SIDDHARTA-2 timing distribution, this results in an earlier component associated with solid stops, mainly below 6 ns.\\
Following atomic capture, the kaonic atom cascade, including X-ray emission, occurs on shorter, density-dependent timescales, typically ranging from $10^{-12}$ to $10^{-10}$ s. Furthermore, the hyperons produced in kaon--nucleus absorption, such as $\Lambda$ and $\Sigma^\pm$, have mean lifetimes of approximately $10^{-10}$ s \cite{ParticleDataGroup:2024cfk}. These timescales are shorter than the separation associated with the different kaon moderation times.
As a consequence, the charged secondary particles, mainly pions (see Table \ref{tab1}), emitted after nuclear absorption reach the scintillators earlier for solid than for gaseous stops. This characteristic time structure provides a time-based tagging method for discriminating gaseous and solid--target kaonic atom events, enabling an efficient suppression of background originating from kaons absorbed in the Kapton windows while preserving X-ray events associated with kaons stopped in the gas target.\\
The detector consists of 12 plastic-scintillator modules arranged around the cylindrical chamber, plus two additional scintillators placed below the chamber to increase the covered solid angle. Each barrel module is based on an EJ-200 (ELJEN TECHNOLOGY) plastic scintillator with dimensions $260 \times 110 \times 10$ mm$^3$, segmented into three strips to minimize the light path-length spread, and read out at both ends by Hamamatsu R10533 photomultipliers through multi-reflection light guides, as shown in Fig. \ref{fig:v1_layout}. The complex light-guide geometry was adopted to match the limited available space outside the vacuum chamber and inside the lead shielding of the apparatus. A prototype of the detector, tested with a 170 MeV/$c$ pion beam at PSI, achieved a time resolution of $746 \pm 53$ ps (FWHM) and a detection efficiency of $96 \pm 2$\%, matching the requirements for SIDDHARTA-2 experiment \cite{Bazzi:2013kwa}.

\begin{table}[htbp]
    \centering
    \caption{Decay channels and branching ratios for various K$^-$p and K$^-$n interactions ($^*$channels which are not producing charged pions) \cite{ParticleDataGroup:2024cfk}.}
    \vspace{3mm}
    \begin{tabular}{ccc}
    \hline
    Interaction & Channel & Branching ratio \\
    \hline
    $K^- p$ & $\Sigma^- \pi^+ \rightarrow (n\pi^-) \pi^+$ & 15.92\% \\
    $K^- p$ & $\Sigma^+ \pi^- \rightarrow (p\pi^0) \pi^-$ & 18.56\% \\
    $K^- p$ & $\Sigma^+ \pi^- \rightarrow (n\pi^+) \pi^-$ & 17.12\% \\
    $K^- p$ & $\Sigma^0 \pi^0 \rightarrow (\Lambda \gamma) \pi^0 \rightarrow ((p \pi^-) \gamma) \pi^0$ & 15.52\% \\
    $K^- p$ & $\Sigma^0 \pi^0 \rightarrow (\Lambda \gamma) \pi^0 \rightarrow ((n \pi^0) \gamma) \pi^0$ & 8.72\%$^*$ \\
    $K^- p$ & $\Lambda \pi^0 \rightarrow (p \pi^-) \pi^0$ & 2.66\% \\
    $K^- p$ & $\Lambda \pi^0 \rightarrow (n \pi^0) \pi^0$ & 1.54\%$^*$ \\
    $K^- n$ & $\Sigma^- \pi^0 \rightarrow (n\pi^-) \pi^0$ & 4.32\% \\
    $K^- n$ & $\Sigma^0 \pi^- \rightarrow (\Lambda \gamma) \pi^- \rightarrow ((p\pi^-) \gamma) \pi^-$ & 2.76\% \\
    $K^- n$ & $\Sigma^0 \pi^- \rightarrow (\Lambda \gamma) \pi^- \rightarrow ((n\pi^0) \gamma) \pi^-$ & 1.56\% \\
    $K^- n$ & $\Lambda \pi^- \rightarrow (p\pi^-) \pi^-$ & 7.27\% \\
    $K^- n$ & $\Lambda \pi^- \rightarrow (n\pi^0) \pi^-$ & 4.09\% \\
    \hline
    \end{tabular}
    \label{tab1}
\end{table}

\section{Monte Carlo simulations}
\begin{figure}[htbp]
    \centering
    \includegraphics[width=0.72\textwidth]{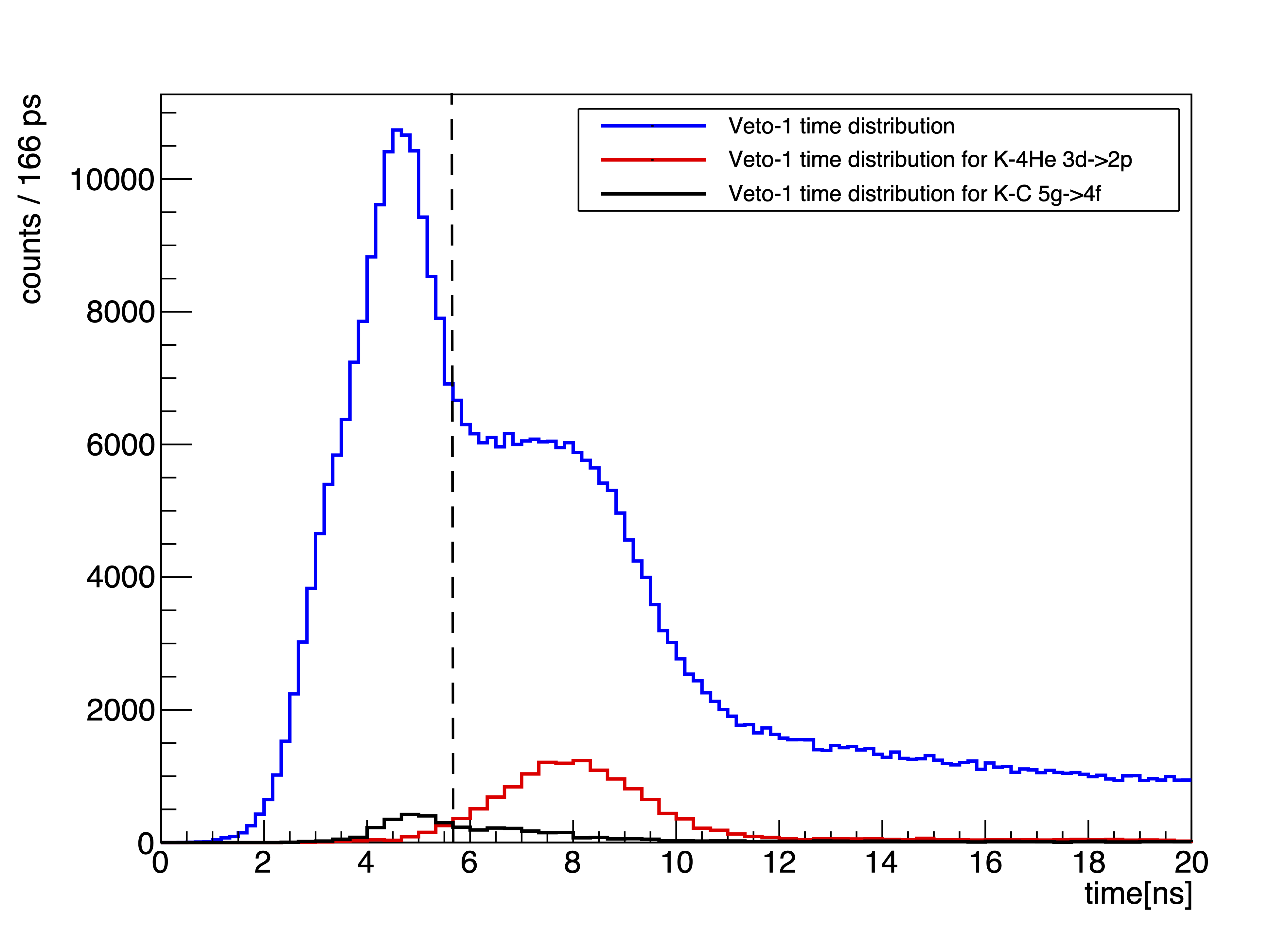}
    \caption{Monte Carlo timing spectrum of the Veto-1 system. The simulated distributions associated with kaonic helium L$_\alpha$ (red line) and kaonic carbon $5g \rightarrow 4f$ (black line) X-ray transitions are superimposed to the total Veto-1 spectrum (blue line).The dashed line defines the prompt rejection window used to suppress solid-origin events.}
    \label{fig:mc_v1}
\end{figure}

\begin{figure}[htbp]
    \centering
    \includegraphics[width=0.72\textwidth]{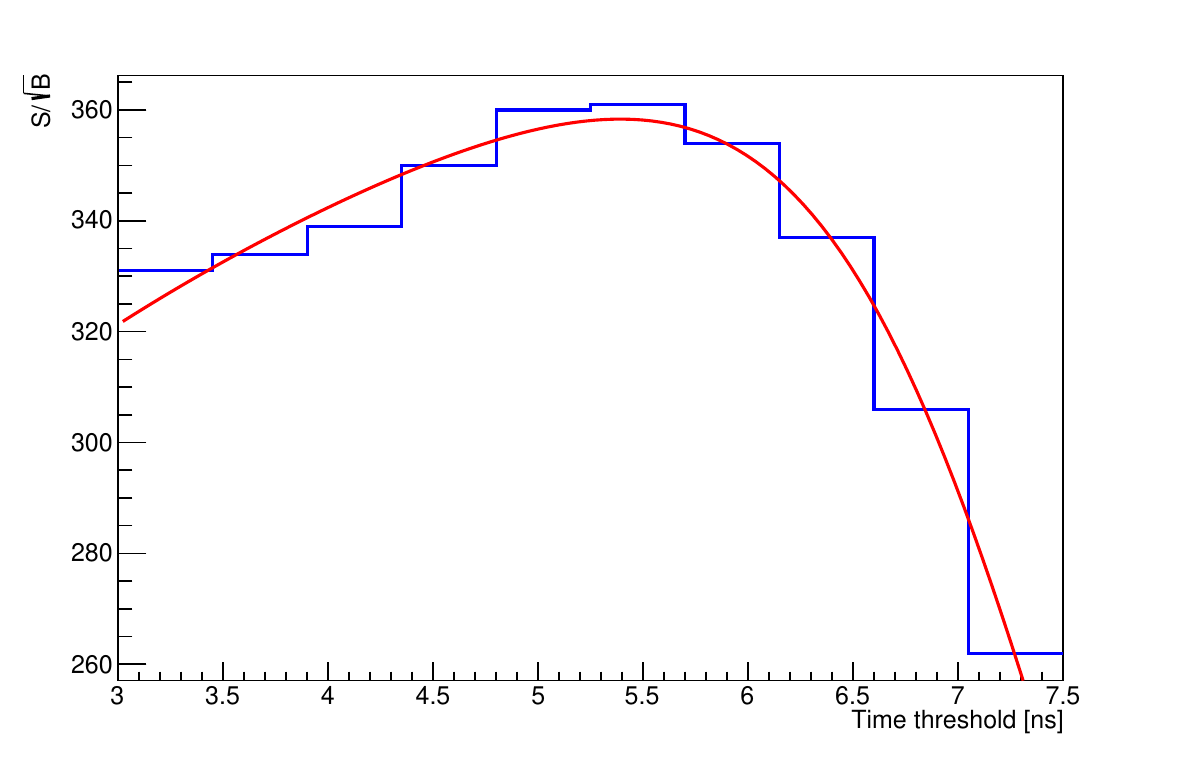}
    \caption{Monte Carlo optimization of the Veto-1 prompt-rejection threshold. The figure of merit $S/\sqrt{B}$ for the kaonic helium L$_\alpha$ peak is shown as a function of the applied Veto-1 time threshold. The maximum of the distribution identifies the optimal threshold at 5.6 ns.}
    \label{fig:mc_v1_opt}
\end{figure}

\begin{figure}[htbp]
     \centering
     \includegraphics[width=1\textwidth]{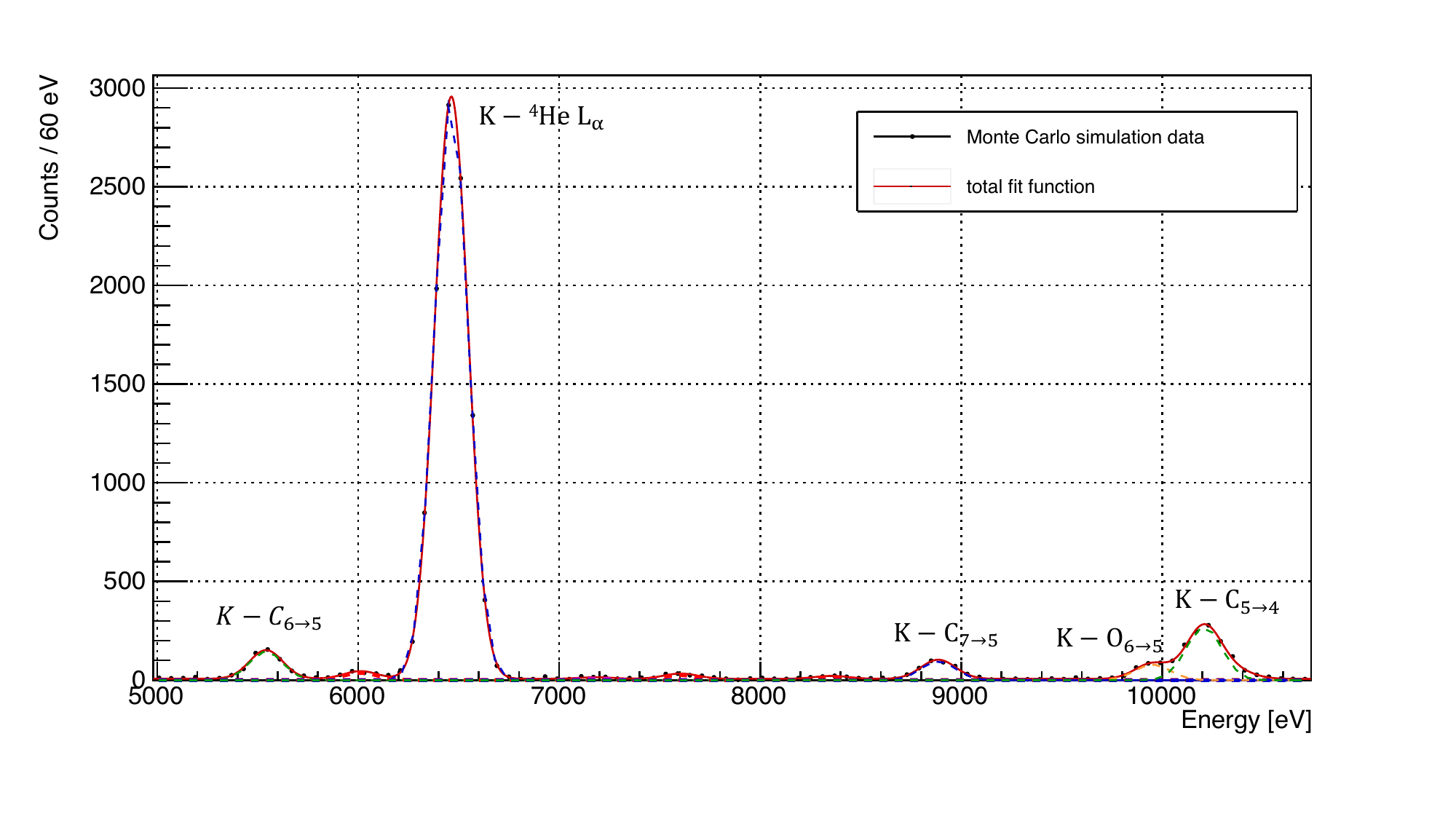}
     \caption{Monte Carlo energy spectrum obtained using the optimized Veto-1 time threshold of 5.6 ns. The spectrum shows the kaonic helium L$_\alpha$ transition together with several lines originating from kaons stopped in the Kapton windows.}
     \label{fig:mc_v1_energy}
\end{figure}

\noindent
The Monte Carlo simulation used for the Veto-1 optimization is based on the SIDDHARTA-2 GEANT4 model already employed for the evaluation of kaon stopping distributions and X-ray detection efficiencies \cite{Sirghi:2023scw,Sirghi:2022tvv}. Within this framework, the kaons are transported from the DA$\Phi$NE e$^+$e$^-$ interaction point through the beam pipe and the setup materials up to their stopping point either in the gas or in the surrounding solid elements. Once a kaonic atom is formed at the stopping point, the corresponding X-rays are generated isotropically assuming a 100\% yield for the purpose of the timing study. The simulation also includes the subsequent nuclear absorption process and the production of secondary charged particles according to the branching ratios reported in Table \ref{tab1} \cite{ParticleDataGroup:2024cfk}.\\
For the Veto-1 optimization, the quantity of interest is the time difference between the kaon-trigger signal and the hit released in the outer scintillators by charged particles produced after the $K^{-}$ nuclear absorption. The simulated timing spectrum is shown in Fig. \ref{fig:mc_v1}. Events associated with kaonic carbon X-rays, generated by kaons stopped in the Kapton window, populate the prompt component, while the kaonic helium contribution is shifted to larger time values because of the longer slowing-down and capture process in the gaseous target. The timing distribution also exhibits a long tail towards later times, mainly associated with K$^+$ decays and beam-induced electromagnetic background events asynchronous with the $\phi \rightarrow K^+K^-$ production. \\
In order to determine the optimal rejection threshold, a dedicated Monte Carlo study was performed by generating simulated energy spectra, including the transitions that are the most relevant for the present analysis, i.e. the kaonic helium-4 $3d\to2p$ (L$_\alpha$) and the Kapton-induced lines.\\
The Veto-1 time threshold was scanned between 3.0 and 7.5 ns and, for each threshold, the figure of merit $S/\sqrt{B}$ was evaluated for the kaonic helium L$_\alpha$ peak, where $S$ is the kaonic helium signal and $B$ is the residual background. 
The choice of $S/\sqrt{B}$ as the figure of merit is motivated by the expected experimental conditions for kaonic deuterium measurements, where the signal is significantly smaller than the background.
As shown in Fig. \ref{fig:mc_v1_opt}, the maximum of the distribution is found at 5.6 ns. This value defines the optimal threshold, providing the best compromise between the suppression of prompt solid-origin events and the preservation of the gaseous kaonic helium signal.\\
The corresponding Monte Carlo energy spectrum shown in Fig. \ref{fig:mc_v1_energy} obtained with the optimized Veto-1 threshold exhibits the kaonic helium L$_\alpha$ peak, together with several lines originating from kaons stopped in the Kapton windows, among which the kaonic carbon $5g \rightarrow 4f$ transition represents the dominant contribution. By comparing the simulated spectra with and without the Veto-1 selection the numbers of events associated with the kaonic helium L$_\alpha$ and kaonic carbon $5g \rightarrow 4f$ transitions were extracted, and the suppression factors were found to be $(4 \pm 2)\%$ for the kaonic helium L$_\alpha$ line and $(44 \pm 6)\%$ for the kaonic carbon $5g \rightarrow 4f$ transition. The quoted uncertainties include the effects of the systematic variations considered in the simulation, in particular the uncertainties on the gas density and on the thickness and density of the Kapton entrance window. These values provide the benchmark for the experimental validation presented in the next section.

\section{Kaonic helium measurement}
\subsection{Experimental time spectrum}
\begin{figure}[htbp]
    \centering
    \includegraphics[width=0.72\textwidth]{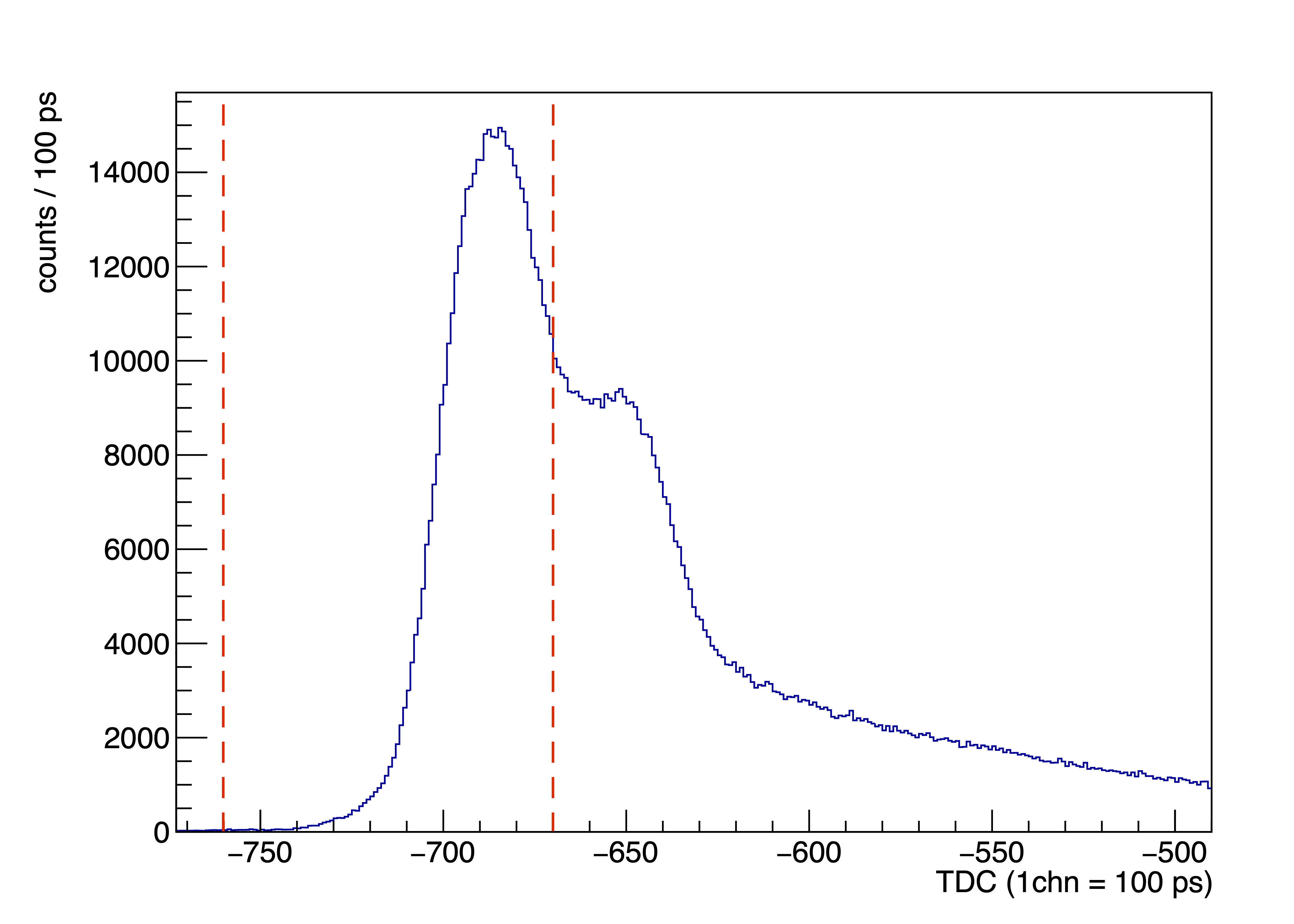}
    \caption{Experimental Veto-1 timing distribution measured during the kaonic helium-4 run at 2.25 g/l. The red dashed lines indicate the time region rejected in the analysis.}
    \label{fig:exp_v1_time}
\end{figure}

\noindent
The Veto-1 performance was investigated during the SIDDHARTA-2 kaonic helium-4 run, performed with a target density of 2.25 g/l and an integrated luminosity of 12 pb$^{-1}$. The Veto-1 timing distribution measured in coincidence with the kaon trigger is shown in Fig. \ref{fig:exp_v1_time}. The prompt region corresponds to kaons stopped in the solid elements of the setup, while the delayed component is associated with kaons slowed down and captured inside the helium gas.\\
The rejection window defined from the Monte Carlo study was translated into the experimental TDC scale and applied to reject prompt events. Thus, Veto-1 provides an event-by-event timing discriminator for the origin of the X-ray, complementing the electromagnetic background suppression based on kaon trigger and SDD timing information.

\subsection{Energy spectrum and suppression factors}
\begin{figure}[htbp]
    \centering
    \includegraphics[width=0.88\textwidth]{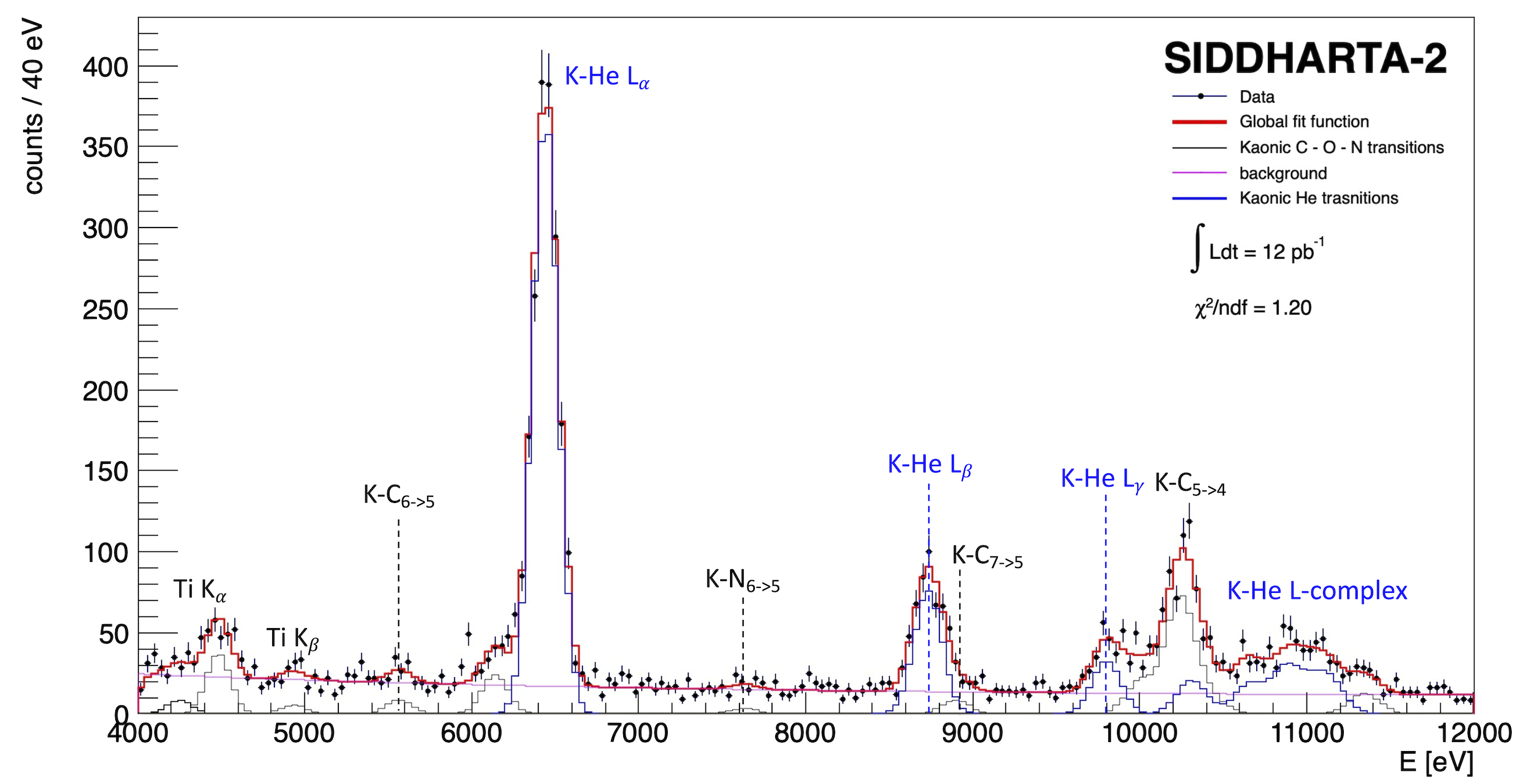}
    \caption{Kaonic helium-4 energy spectrum for the 2.25 g/l SIDDHARTA-2 run and corresponding global fit. The kaonic helium transitions and the contaminant lines from kaons stopped in the Kapton window are modelled by Gaussian functions, while the continuum background is described by a decreasing exponential function.}
    \label{fig:khe_fit}
\end{figure}

\begin{figure}[htbp]
    \centering
    \includegraphics[width=0.88\textwidth]{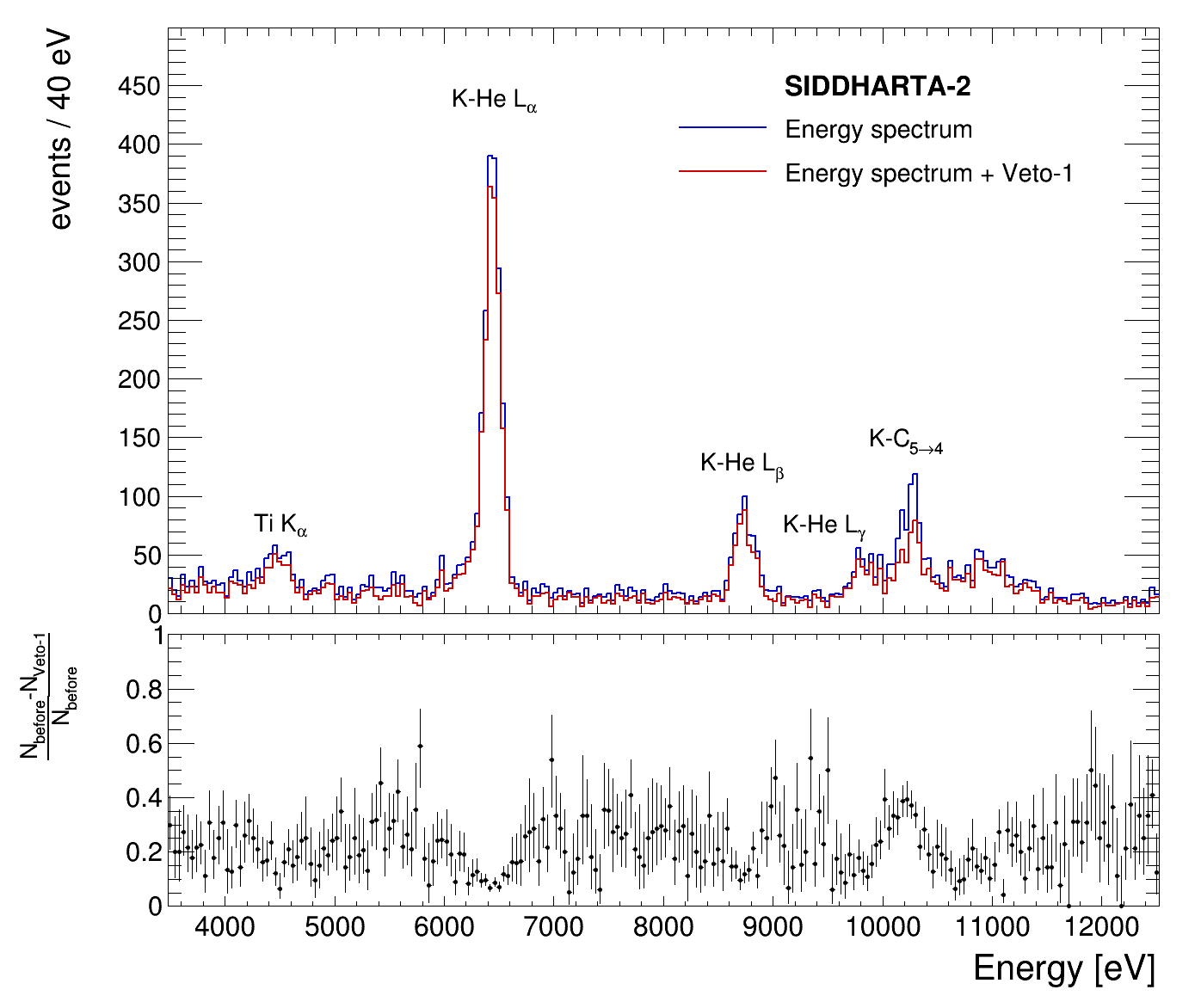}
    \caption{Comparison of the experimental energy spectra acquired before (blue) and after (red) the application of the Veto-1 selection. The lower panel shows the bin-by-bin fraction of events rejected by Veto-1, \((N_{\mathrm{before}}-N_{\mathrm{Veto-1}})/N_{\mathrm{before}}\). Since the events surviving the Veto-1 selection form a subset of the original sample, the uncertainties are calculated as 68.3\% Clopper–Pearson binomial confidence intervals.}
    \label{fig:khe_veto_compare}
\end{figure}

\noindent
Fig. \ref{fig:khe_fit} shows the kaonic helium-4 energy spectrum after the electromagnetic background rejection as described in \cite{Sgaramella:2023jsc}. The dominant peak is the kaonic helium L$_\alpha$ transition at 6.46 keV, while the higher-energy region contains the kaonic helium L$_\beta$ and L$_\gamma$ lines, together with transitions from kaons stopped in Kapton. In particular, the kaonic carbon $5g \rightarrow 4f$ transition at 10.2 keV is the most relevant contaminant for the present study due to its high statistics.\\
The number of events for the kaonic helium L$_\alpha$ and kaonic carbon $5g \rightarrow 4f$ transitions were extracted from the fitted peak areas and compared before and after applying the Veto-1 rejection. The effect of the Veto-1 is shown in Fig. \ref{fig:khe_veto_compare}, where the carbon line is visibly suppressed, whereas the kaonic helium L$_\alpha$ peak is only marginally affected. The corresponding suppression factors are summarized in Table \ref{tab:v1_reduction}. Experimentally, the kaonic carbon $5g \rightarrow 4f$ line is reduced by $48 \pm 7\,\%$, while the kaonic helium L$_\alpha$ signal decreases by only $8 \pm 1\,\%$.\\
In addition to the suppression of the kaonic carbon lines, the Veto-1 selection reduces the continuous background by approximately 20--30\%, as shown in Fig. \ref{fig:khe_veto_compare}. This reduction results from the rejection of continuum events falling within the prompt timing region excluded by the Veto-1 selection.

\begin{table}[htbp]
    \centering
    \caption{Suppression factors measured for the kaonic helium L$_\alpha$ and kaonic carbon $5g \rightarrow 4f$ transitions and comparison with the Monte Carlo expectation.}
    \vspace{3mm}
    \begin{tabular}{lcc}
        \hline
        Transition & Experimental data & Monte Carlo simulation \\
        \hline
        K-$^4$He L$_\alpha$ & $8 \pm 1\,\%$ & $4 \pm 2 \,\%$ \\
        K-C $5g \rightarrow 4f$ & $48 \pm 7\,\%$ & $44 \pm 6 \,\%$ \\
        \hline
    \end{tabular}
    \label{tab:v1_reduction}
\end{table}

\noindent
The kaonic helium data demonstrate the capability of Veto-1 to discriminate X-rays produced in the gaseous target from those originating in the solid elements surrounding it. 
The measured suppression factors are consistent with the Monte Carlo predictions within two standard deviations.
The prompt component associated with the kaonic carbon line is suppressed by about 50\%, while the signal from gaseous kaonic helium is reduced only at the few-percent level. Therefore, the experimental data confirm the validity of the timing-based selection between solid and gas events, as predicted by the simulation.\\

\section{Conclusions}
\noindent
The characterization of the SIDDHARTA-2 Veto-1 system using kaonic helium-4 data is presented. The detector exploits the time difference between prompt kaon absorption in solid materials and delayed absorption in the gaseous target to reject background X-rays generated in the Kapton target walls. \\
The measured performance confirms the validity of the method. After applying the prompt rejection window, the kaonic carbon $5g \rightarrow 4f$ line is suppressed by $48 \pm 7 \,\%$, whereas the kaonic helium L$_\alpha$ transition decreases by only $8 \pm 1 \,\%$. The observed behaviour is consistent with the Monte Carlo prediction and demonstrates the capability of Veto-1 to discriminate between solid-origin and gas-origin kaonic atom X-rays. This suppression is particularly important for the planned first measurement of kaonic deuterium, where the expected X-ray yield is extremely low and an effective reduction of the Kapton-induced background is essential for a reliable signal extraction.\\
At the same time, the measured suppression provides a useful diagnostic of the origin of spectral lines: a weak suppression is consistent with emission from the gaseous target, whereas a strong suppression indicates a significant contribution from kaons stopping in solid materials. Veto-1 therefore acts not only as a background-rejection detector, but also as a diagnostic tool that strengthens the interpretation of the measured spectrum. By exploiting timing information alone, without requiring charged-particle tracking or vertex reconstruction, the method offers a simplified alternative to more complex tracking-based approaches and demonstrates a methodology that can be effectively applied in future kaonic atom experiments employing gaseous targets.

\section*{Acknowledgments}
We thank C. Capoccia from LNF-INFN and H. Schneider, L. Stohwasser, and D. Pristauz-Telsnigg from Stefan Meyer-Institut for their fundamental contribution in designing and building the SIDDHARTA-2 setup. We thank as well the DA$\Phi$NE staff for the excellent working conditions and permanent support. Special thanks to Catia Milardi for her continued support and contribution during the data taking. Part of this work was supported by the INFN (KAONNIS project); the Austrian Science Fund (FWF): [P24756-N20 and P33037-N]; the Croatian Science Foundation under the project IP-2022-10-3878; the EU STRONG-2020 project (Grant Agreement No. 824093); the EU Horizon 2020 project under the MSCA (Grant Agreement 754496); the Japan Society for the Promotion of Science JSPS KAKENHI Grant No. JP18H05402; the Polish Ministry of Science and Higher Education grant No. 7150/E-338/M/2018 and the Polish National Agency for Academic Exchange (grant no PPN/BIT/2021/1/00037); the EU Horizon 2020 research and innovation programme under project OPSVIO (Grant Agreement No. 101038099). This article/publication is based upon work from COST Action CA24131-ENRICH, supported by COST (European Cooperation in Science and Technology, http://www.cost.eu/).

\bibliographystyle{JHEP}
\bibliography{biblio.bib}

\providecommand{\href}[2]{#2}\begingroup\raggedright\begin{thebibliography}{10}

\bibitem{Curceanu:2019uph}
C.~Curceanu et~al., \emph{{The modern era of light kaonic atom experiments}},
  \href{https://doi.org/10.1103/RevModPhys.91.025006}{\emph{Rev. Mod. Phys.}
  {\bfseries 91} (2019) 025006}.

\bibitem{Curceanu:2026zjg}
C.~Curceanu, F.~Sgaramella, M.~Bazzi, T.~Hashimoto, M.~Iliescu, A.~Scordo
  et~al., \emph{{Light kaonic atoms as probes of fundamental interactions in
  strange systems}},
  \href{https://doi.org/10.1016/j.ppnp.2026.104226}{\emph{Prog. Part. Nucl.
  Phys.} {\bfseries 147} (2026) 104226}.

\bibitem{Cieply:2016jby}
A.~Ciepl\'y, M.~Mai, U.-G.~Mei\ss{}ner and J.~Smejkal, \emph{{On the pole
  content of coupled channels chiral approaches used for the $\bar{K}N$
  system}}, \href{https://doi.org/10.1016/j.nuclphysa.2016.04.031}{\emph{Nucl.
  Phys. A} {\bfseries 954} (2016) 17}.

\bibitem{Milardi:2018sih}
C.~Milardi et~al., \emph{{Preparation Activity for the Siddharta-2 Run at
  DA\ensuremath{\Phi}NE}},
  \href{https://doi.org/10.18429/JACoW-IPAC2018-MOPMF088}{\emph{JACoW} (2018)
  }.

\bibitem{Milardi:2021khj}
C.~Milardi et~al., \emph{{DA{\ensuremath{\Phi}}NE Commissioning for SIDDHARTA-2
  Experiment}},
  \href{https://doi.org/10.18429/JACoW-IPAC2021-TUPAB001}{\emph{JACoW}
  {\bfseries IPAC2021} (2021) TUPAB001}.

\bibitem{Milardi:2024efr}
C.~Milardi et~al., \emph{{DAFNE operation strategy for the observation of the
  kaonic deuterium}},
  \href{https://doi.org/10.18429/JACoW-IPAC2024-WEPR17}{\emph{JACoW} {\bfseries
  IPAC2024} (2024) WEPR17}.

\bibitem{Jensen:2001ax}
T.S.~Jensen and V.E.~Markushin, \emph{{Scattering of light exotic atoms in
  excited states}}, \href{https://doi.org/10.1140/epjd/e20020069}{\emph{Eur.
  Phys. J. D} {\bfseries 19} (2002) 165}.

\bibitem{Jensen:2002wq}
T.S.~Jensen and V.E.~Markushin, \emph{{Collisional deexcitation of exotic
  hydrogen atoms in highly excited states. 1. Cross-sections}},
  \href{https://doi.org/10.1140/epjd/e2002-00207-y}{\emph{Eur. Phys. J. D}
  {\bfseries 21} (2002) 261}.

\bibitem{PhysRevLett.3.61}
T.B.~Day, G.A.~Snow and J.~Sucher, \emph{Suppression of $p$-state capture in
  (${K}^{\ensuremath{-}}, p$) atoms},
  \href{https://doi.org/10.1103/PhysRevLett.3.61}{\emph{Phys. Rev. Lett.}
  {\bfseries 3} (1959) 61}.

\bibitem{SIDDHARTA:2013ftj}
{\scshape SIDDHARTA} collaboration, \emph{{Preliminary study of kaonic
  deuterium X-rays by the SIDDHARTA experiment at DAFNE}},
  \href{https://doi.org/10.1016/j.nuclphysa.2013.03.001}{\emph{Nucl. Phys. A}
  {\bfseries 907} (2013) 69}.

\bibitem{Sirghi:2023wok}
F.~Sirghi et~al., \emph{{SIDDHARTA-2 apparatus for kaonic atoms research on the
  DA\ensuremath{\Phi}NE collider}},
  \href{https://doi.org/10.1088/1748-0221/19/11/P11006}{\emph{JINST} {\bfseries
  19} (2024) P11006}.

\bibitem{Sgaramella:2023orc}
F.~Sgaramella et~al., \emph{{Measurements of high-n transitions in intermediate
  mass kaonic atoms by SIDDHARTA-2 at DA$\mathrm {\Phi }$NE}},
  \href{https://doi.org/10.1140/epja/s10050-023-00976-y}{\emph{Eur. Phys. J. A}
  {\bfseries 59} (2023) 56}.

\bibitem{Sgaramella:2023jsc}
F.~Sgaramella et~al., \emph{{First measurement of kaonic helium-4 M-series
  transitions}}, \href{https://doi.org/10.1088/1361-6471/ad34ea}{\emph{J. Phys.
  G} {\bfseries 51} (2024) 055103}.

\bibitem{Sirghi:2023scw}
D.L.~Sirghi et~al., \emph{{New measurements of kaonic helium-4 L-series X-rays
  yields in gas with the SIDDHARTINO setup}},
  \href{https://doi.org/10.1016/j.nuclphysa.2022.122567}{\emph{Nucl. Phys. A}
  {\bfseries 1029} (2023) 122567}.

\bibitem{Sgaramella:2024mnb}
F.~Sgaramella et~al., \emph{{Kaonic Helium-4 $L$-series Yield Measurement at
  2.25 g/l Density by SIDDHARTA-2 at DA$\Phi $NE}},
  \href{https://doi.org/10.5506/APhysPolBSupp.17.1-A8}{\emph{Acta Phys. Polon.
  Supp.} {\bfseries 17} (2024) 1}.

\bibitem{Miliucci:2021wbj}
M.~Miliucci et~al., \emph{{Silicon drift detectors system for high-precision
  light kaonic atoms spectroscopy}},
  \href{https://doi.org/10.1088/1361-6501/abeea9}{\emph{Measur. Sci. Tech.}
  {\bfseries 32} (2021) 095501}.

\bibitem{Miliucci:2022lvn}
M.~Miliucci et~al., \emph{{Large area silicon drift detectors system for high
  precision timed x-ray spectroscopy}},
  \href{https://doi.org/10.1088/1361-6501/ac777a}{\emph{Measur. Sci. Tech.}
  {\bfseries 33} (2022) 095502}.

\bibitem{ParticleDataGroup:2024cfk}
{\scshape Particle Data Group} collaboration, \emph{{Review of particle
  physics}}, \href{https://doi.org/10.1103/PhysRevD.110.030001}{\emph{Phys.
  Rev. D} {\bfseries 110} (2024) 030001}.

\bibitem{Bazzi:2013kwa}
M.~Bazzi et~al., \emph{{Characterization of the SIDDHARTA-2 second level
  trigger detector prototype based on scintillators coupled to a prism
  reflector light guide}},
  \href{https://doi.org/10.1088/1748-0221/8/11/T11003}{\emph{JINST} {\bfseries
  8} (2013) T11003}.

\bibitem{Sirghi:2022tvv}
D.~Sirghi et~al., \emph{{A new kaonic helium measurement in gas by SIDDHARTINO
  at the DA\ensuremath{\Phi}NE collider*}},
  \href{https://doi.org/10.1088/1361-6471/ac5dac}{\emph{J. Phys. G} {\bfseries
  49} (2022) 055106}.

\end{thebibliography}\endgroup

\end{document}